\documentclass[a4paper,11pt]{article}
\pdfoutput=1 % if your are submitting a pdflatex (i.e. if you have
\usepackage{graphicx} %package to manage images
\usepackage{subcaption}
\usepackage{array}
\newcolumntype{P}[1]{>{\centering\arraybackslash}p{#1}}
\usepackage{floatrow}
\graphicspath{ {./images/} }

\usepackage{jinstpub} % for details on the use of the package, please

\usepackage{amsmath}  
\usepackage{lineno}

\usepackage[utf8]{inputenc}
\usepackage{siunitx}

\usepackage{chemformula}
\usepackage{mhchem}

\usepackage{hyperref}
\usepackage{orcidlink}

\title{Design of a \ch{BaF2}-Plastic Phoswich Detector for the Characterization of Mixed Fields in Ion Beam Therapy}
\author[a,e]{Lara Dippel \orcidlink{0000-0002-2016-3275},}
\author[a,f]{Dzmitry Kazlou \orcidlink{0009-0002-2658-2347},}
\author[a,e]{Hans-Georg Zaunick \orcidlink{0000-0002-6835-0109},}
\author[a,e]{Roman Bergert \orcidlink{0000-0003-4109-7534},}
\author[b,c,d,e]{Kilian-Simon Baumann \orcidlink{0000-0003-1223-523X},}
\author[a,e,f]{and Kai-Thomas Brinkmann \orcidlink{0000-0002-4387-8193}}

\emailAdd{lara.dippel@physik.uni-giessen.de}

\affiliation[a]{$2\textsuperscript{nd}$ Physics Institute Justus Liebig University,\\ Giessen, Germany}
\affiliation[b]{Institute of Medical Physics and Radiation Safety, University of Applied Sciences,\\ Giessen, Germany}
\affiliation[c]{University Hospital Giessen-Marburg, Clinic for Radiation Oncology,\\ Marburg, Germany}
\affiliation[d]{Marburg Ion Beam Therapy Center,\\ Marburg, Germany}
\affiliation[e]{LOEWE Research Cluster for Advanced Medical Physics in Imaging and Therapy (ADMIT), TH Mittelhessen University of Applied Sciences\\ Giessen, Germany}
\affiliation[f]{Helmholtz Research Academy (HFHF), GSI Helmholtz Centre for Heavy Ion Research, Campus Giessen, Germany}

\date{\today}

\abstract{Mixed radiation fields arising from nuclear fragmentation in ion-beam therapy require detector systems capable of identifying a wide range of secondary particles to accurately characterize out-of-field dose contributions.
This work presents a \ch{BaF_2}-plastic phoswich detector and reports its first operational results in a medical facility.
The detector combines a fast plastic scintillator with a \ch{BaF_2} crystal featuring a fast and slow scintillation decay time, read out by a single photomultiplier tube.
Particle identification is achieved through pulse shape discrimination (PSD), exploiting the distinct scintillation decay times of the two materials via short- and long-gate charge integration.
The resulting PSD distributions show distinct bands corresponding to different particle species and to different hydrogen isotopes for lower energies.
A first measurement campaign was conducted at the Marburg Ion Beam Therapy Center using a \qty{330.84}{A\mega\electronvolt} carbon ion beam on a water phantom, demonstrating the detector's ability to resolve distinct particle types in a clinically relevant mixed radiation field.
The particle assignment is supported by a Geant4 simulation of the setup, and the relative particle yields extracted from the measurement are compared with the simulated yields.
These results establish the detector as a promising tool for particle-resolved radiation field characterization in ion-beam therapy, with future work focused on energy calibration to enable relative dosimetry.}

\begin{document}

\maketitle

\section{Introduction}
\label{sec:introduction}

Phoswich detectors (short for phosphor sandwich) consist of multiple scintillator materials with different decay times read out by a single photosensor \cite{WilkinsonPhoswich}.
By exploiting the differing scintillation light pulse shapes of the individual materials, particle identification (PID) via pulse shape discrimination (PSD) is possible, allowing different types of radiation to be distinguished from a single combined signal.
Beyond particle-type discrimination, the energy deposited in each layer can additionally be used to estimate particle energy, further extending the detector's capability for radiation field characterization.
Phoswich-based PSD techniques have a long history of use in mixed neutron-gamma and neutron-proton fields \cite{TAKADA2001512, ChandrikamohanPSD, MinPhoswich}, where particle species can be separated by their characteristic clustering in short-gate/long-gate pulse shape analysis.
Similar particle-discrimination concepts based on differential energy loss have more recently been adapted specifically for hadrontherapy applications, for example using a plastic-CeBr$_3$ $\Delta E$-$E$ telescope configuration \cite{gesson_calibration_2026}.

In ion-beam therapy, nuclear fragmentation of the primary beam in the patient and surrounding material produces mixed radiation fields that comprise a broad spectrum of secondary particles, including protons, light fragments, neutrons, and gamma rays \cite{GolovkovFragmentation, marafini_secondary_2017, rucinski_secondary_2018}.
These secondary particles contribute to the out-of-field dose received by the patient \cite{bolzonella_outfield_2025}. Accurate, particle-resolved characterization of this mixed field is therefore needed both for assessing the out-of-field dose \cite{bolzonella_outfield_2025} and for treatment monitoring based on secondary particles \cite{muraro_monitoring_2016, toppi_monitoring_2021}.
A variety of detector concepts have been developed to characterize this secondary radiation field, including scintillating-fiber trackers for charged fragment tracking \cite{toppi_monitoring_2021}, pixelated semiconductor detectors such as Timepix \cite{uher_detection_2011} and dedicated neutron trackers \cite{marafini_mondo_2016}, alongside passive techniques such as fluorescent nuclear track detectors \cite{akselrod_fluorescent_2018} and solid-state microdosimeters reviewed in  \cite{tran_review_2025}.
Phoswich-based PSD techniques in particular have previously been demonstrated to separate particle species and isotopes by their characteristic clustering in short-gate/long-gate pulse shape analysis \cite{TAKADA2001512, Novotny_1998}.
Phoswich detectors could complement these approaches by measuring particle species and their corresponding energies simultaneously, allowing a further characterization of the out-of-field dose.

This paper presents the design of a \ch{BaF_2}-plastic phoswich detector developed for the invesitgation of particle yields as a function of particle type, together with first operational results from measurements with a carbon beam at the Marburg Ion Beam Therapy Center and a comparison with a Geant4 simulation of the setup.

\section{Materials and Methods}
\label{sec:methods}

\subsection{Detector Design}
\label{subsec:detectorassembly}
\begin{figure}[htbp]
    \centering
    \includegraphics[width=0.75\textwidth]{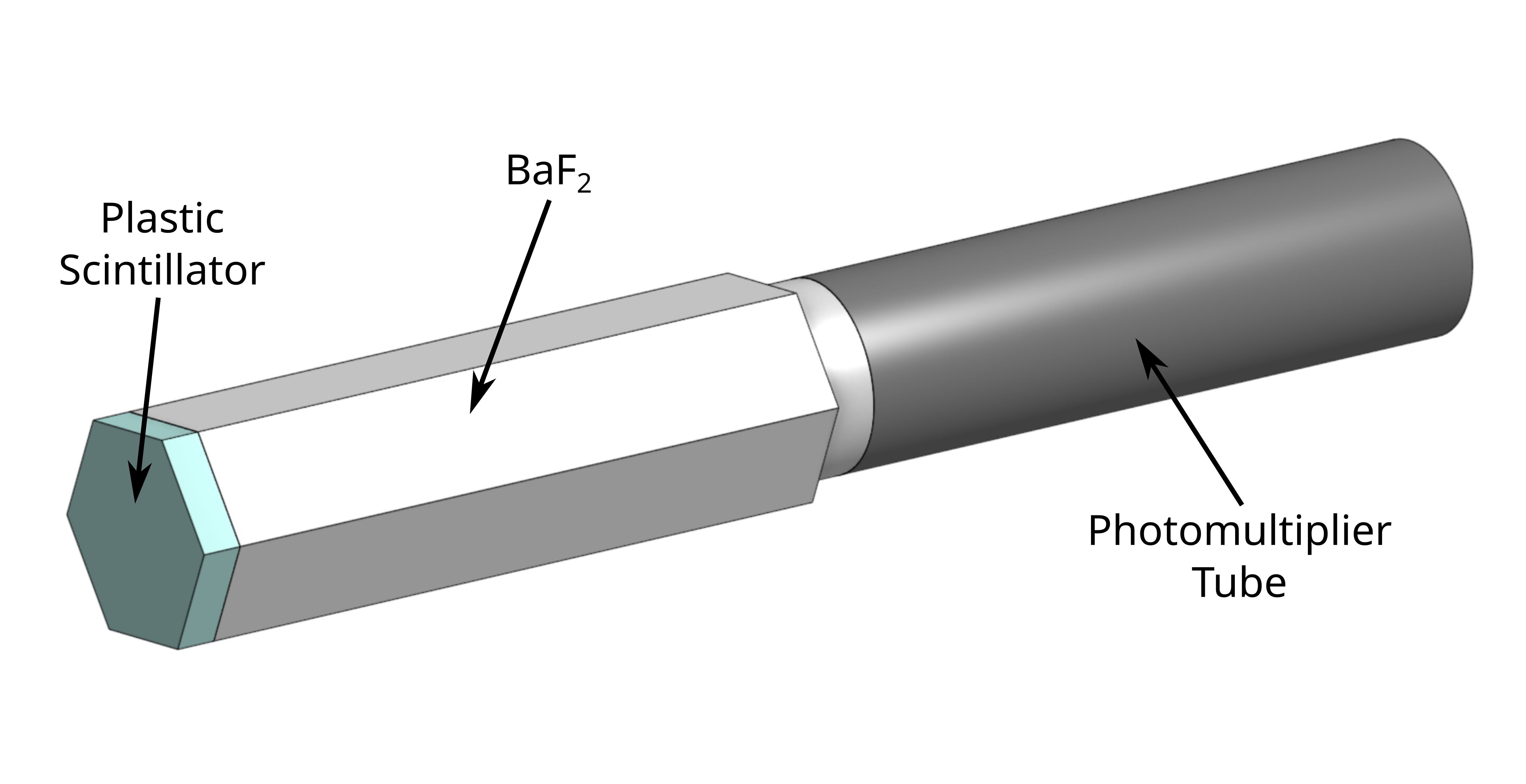}
    \caption{Sketch of the plastic-\ch{BaF_2} phoswich.}
    \label{fig:phoswich}
\end{figure}

The detector system consists of a Barium Fluoride (\ch{BaF_2}) crystal coupled to an NE102A (EJ-212) \cite{eljentechnologyEJ200EJ204} plastic scintillator, both of which were previously used as part of the TAPS electromagnetic calorimeter \cite{Novotny_1998}.
The cross-sectional area of both scintillators is a hexagon with an inner diameter of \qty{5.9}{\centi\meter} and a side length of \qty{3.4}{\centi\meter}.
The plastic has a thickness of \qty{1.5}{\centi\meter}, while the \ch{BaF_2} crystal is \qty{22.5}{\centi\meter} long.
Both scintillators are wrapped in a Polytetrafluoroethylene (PTFE) membrane and aluminum foil with the connecting faces left uncovered.
The plastic is optically coupled to the \ch{BaF_2}, which in turn is coupled to a Hamamatsu R2059-01 photomultiplier tube (PMT) \cite{hamamatsuPhotomultiplierTube}.
Both connections are made using optical grease (Bayer Baysilone M300000).
The entire system is then wrapped in heat-shrink tubing to ensure light-tightness.
A sketch of the detector system is shown in Figure \ref{fig:phoswich}.

\ch{BaF_2} has two scintillation components with decay times of
$\tau_\text{fast}=\qty{0.6}{\nano\second}$ and $\tau_\text{slow}=\qty{630}{\nano\second}$, respectively \cite{Van_Eijk1994-sy, Pots2020-um}.
The relative intensity of the two components depends on the ionization density along the particle track:
the fast-to-slow ratio is larger for electrons and photons than for densely ionizing particles such as protons or heavier fragments \cite{Novotny_1998}.
The plastic scintillator has a single decay time of $\tau_\text{plastic}=\qty{2.4}{\nano\second}$ \cite{eljentechnologyEJ200EJ204}
and therefore contributes only to the fast part of the signal.
The strong charge dependence of quenching in plastics scintillators greatly enhances the PSD reach and improves discrimination capabilities for neutral particles.
Since both scintillators are read out by the same PMT, charged particles traversing the plastic increase the fast component in the combined signal.
Neutral particles such as photons and neutrons are unlikely to interact in the thin plastic layer and mainly deposit energy in the \ch{BaF_2}.
Thus, by comparing the intensities of the fast and slow components, signals can be assigned to particles causing different ionization densities in the detector, which will be discussed in details later (Fig. \ref{fig:PSD}).

To identify particles via PSD, the full detector response is read out and sampled with a CAEN V1730 digitizer, which has a sampling rate of \qty{500}{\mega S\per\second} \cite{CAENV1730}.
This corresponds to a sampling interval of \qty{2}{\nano\second}.
The total record length set on the digitizer for the measurements shown below is \qty{1024}{} samples or \qty{2048}{\nano\second}.
The input range of the digitizer is set to the largest value at \qty{2}{V_{pp}}.
For the high energy deposits that dominate at the Marburg Ion Beam Therapy Center (MIT, Marburg/Germany)\cite{Scheeler:IPAC2016-TUPOY004,witt2025proton,zink2024organization,witt2026feasibility}, the PMT signal exceeds the dynamic range of the digitizer.
Thus, an \qty{18}{\decibel} attenuation is applied to avoid saturation and enable sampling of the entire detector response with the digitizer to perform the PSD analysis.
The digitizer measures in a self-triggering mode, so as soon as the signal reaches a preset amplitude threshold, the trace is recorded.

\subsection{Measurements at the Marburg Ion Beam Therapy Center}
\label{subsec:firstmeasurements}

\begin{figure}[htbp]
    \centering
    \includegraphics[width=0.9\textwidth]{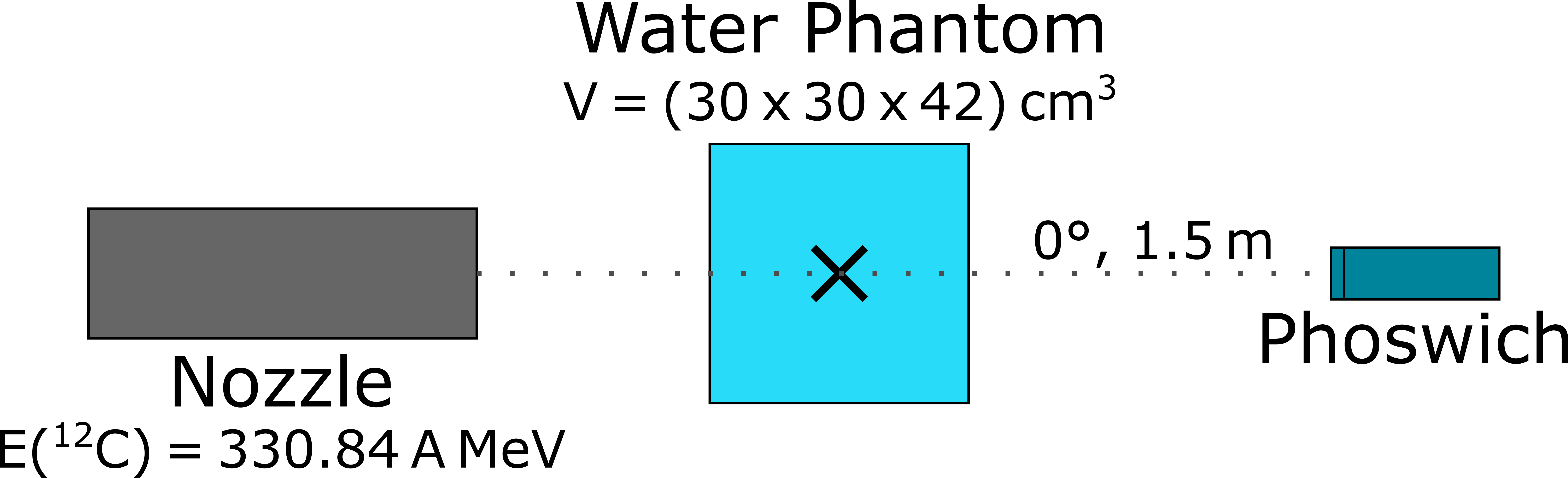}
    \caption{Schematic of the measurement setup at the Marburg Ion Beam Therapy Center (MIT). The \textbf{X} marks the beam's isocenter, which is aligned with the center of the $30 \times 30 \times \qty{45}{\centi\meter\cubed}$ water phantom. The measurement position is at \qty{1.5}{\meter} distance from the isocenter in forward beamline direction.}
    \label{fig:MITSetup}
\end{figure}

A first test of the system was performed at MIT.
To create a field of fragments similar to one resulting from a therapy irradiation, a $30 \times 30 \times \qty{42}{\centi\meter\cubed}$ (L $\times$ W $\times$ H) water phantom was irradiated with a \qty{330.84}{A\mega\electronvolt} carbon ion beam spot with a diameter of \qty{6.9}{\milli\meter} at full-width-half-maximum.
The phantom's center was placed at the isocenter of the beam.
The detector was positioned on the beam axis in forward direction (\ang{0}) with the front of the detector at a \qty{1.5}{\meter} distance from the isocenter.
The primary beam was fully stopped within the water phantom, so no primaries reached the detector.
A schematic of the setup is pictured in Figure \ref{fig:MITSetup}.
The phantom was irradiated over a total time of \qty{2439}{\second}, delivered in multiple spills extracted from the synchrotron.
This total irradiation time includes the inter-spill downtime between individual extractions.

\begin{figure}
    \centering
    \includegraphics[width=0.75\linewidth]{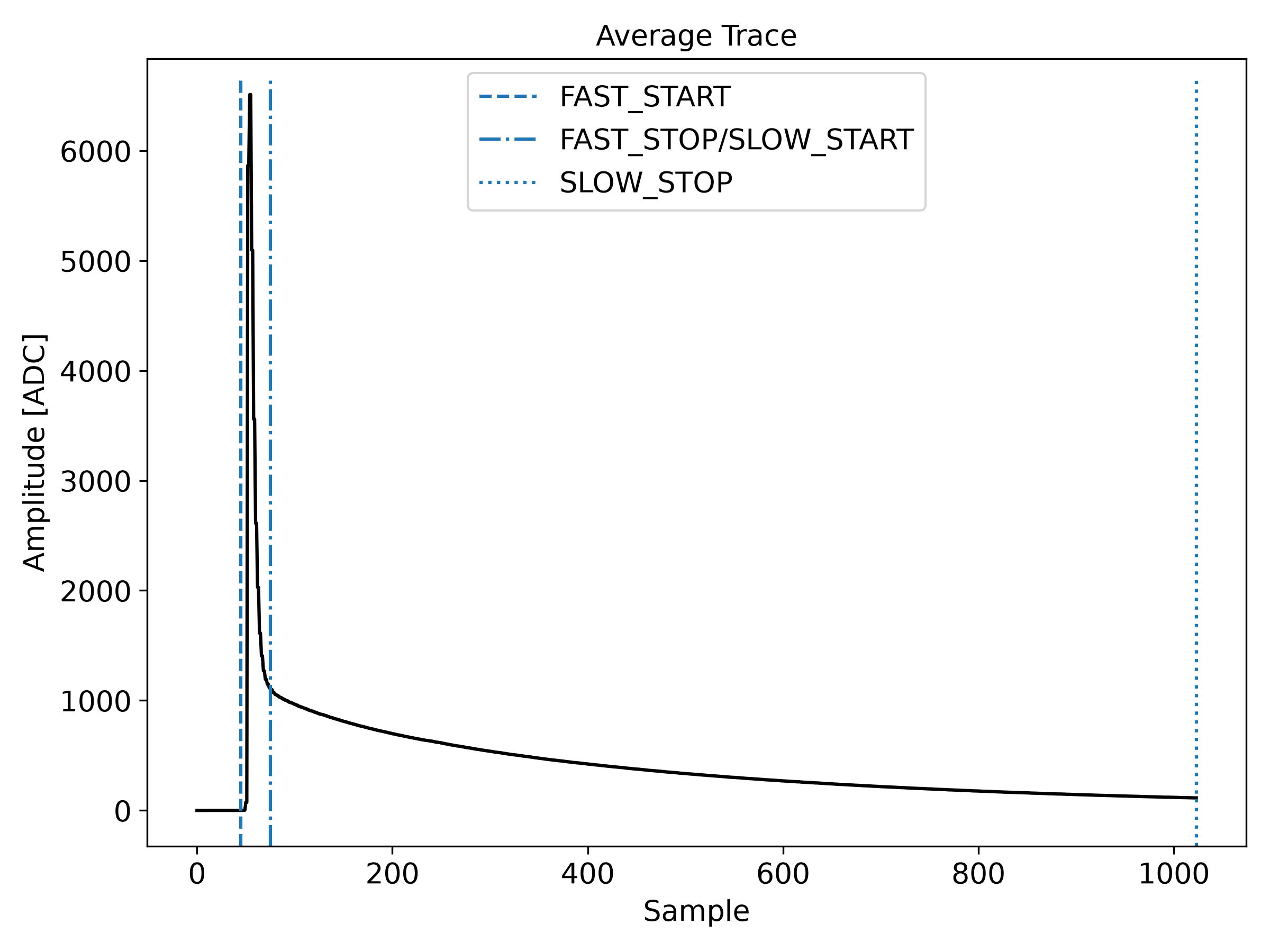}
    \caption{Average sampled trace of the phoswich detector. The fast, sharp peak is predominantly caused by the plastic scintillator while the tail is the slow scintillation response of the \ch{BaF_2} crystal. The integration windows for $Q_\text{fast}$ and $Q_\text{slow}$ are marked.}
    \label{fig:averagetrace}
\end{figure}

A total of \qty{5.91e8}{} primary particles were delivered at an average extraction rate of \qty{1.6e6}{\per\second} within the spills.
Each event contains the sampled detector trace.
Due to the spill structure of the synchrotron and the correspondingly high instantaneous particle rate within each spill, multiple particles may interact with the detector within a single digitizer record, resulting in pile-up events that distort the charge integrals used for the PSD analysis described below.
These events are identified as traces containing more than one peak and are excluded from the analysis before the PSD values are calculated.
Roughly \qty{14}{\percent} of the total events analyzed in this work were disregarded due to pile-ups.
For the PSD analysis, two integration windows were defined on the sampled detector trace.
The first window, $Q_\text{fast}$, is defined from sample 45 to sample 75 (see Fig. \ref{fig:averagetrace}).
The lower bound is set five samples before the peak amplitude of the trace (at sample 50), so as to include the entire rising edge of the plastic scintillator signal.
The window width is chosen to be wide enough to capture the falling edge of the fast plastic component, while stopping short of the region in which the signal is dominated solely by the slow \ch{BaF_2} scintillation component.
Thus, for particles depositing energy in the plastic scintillator, the integral value within this window is dominated by the plastic response.
It does, however, also contain the fast scintillation component of the \ch{BaF_2} as well as the onset of its slow component.
The second window, yielding $Q_\text{slow}$, starts at sample 75 and extends to the end of the recorded trace (sample 1023).
This integral value is dominated by the slow scintillation component of the \ch{BaF_2} crystal.
These boundaries were chosen empirically using the average sampled trace shown in Figure \ref{fig:averagetrace}, balancing complete inclusion of the fast plastic component against contamination from the onset of the slow \ch{BaF_2} decay.

\subsection{Geant4 Simulation}
\label{subsec:simulation}
To compare and validate the particle identification, a Geant4 simulation was developed using version 11.4.2 (released June 17, 2026) \cite{Geant4, AGOSTINELLI2003250, Allison_Geant, ALLISON2016186}.
The geometry of the simulation world replicates the measurement setup described in the previous section.
Instead of the full nozzle setup, a point-like source emitting monoenergetic carbon ions at \qty{330.84}{A\mega\electronvolt} along the beam axis was used as the particle gun.
A \qty{20}{\milli\meter} plastic housing was added around the water target using the \texttt{G4PLEXIGLASS} material.
The phoswich detector was constructed without the wrapping.
No optical photon transport or quenching effects are simulated, so the comparison with the measurement is based on the energy deposited in both scintillators rather than on their light output.
The plastic and \ch{BaF_2} detector segments were implemented as two individual sensitive detectors.
For each event and detector, the energy deposit of individual particles is scored using the PDG encoding \cite{Richardson_2026}.
To account for particles such as neutrons and gammas, which are not directly ionizing, each energy deposit is additionally labeled with the particle that originally entered the detector volume.
This ensures that a proton originating from a (n,p)-reaction is labeled as a neutron event and not mistaken for a proton created in the scattering process.
The simulation was performed using \qty{1e7}{} .\footnote{The following Geant4 physics constructors were used: \texttt{G4EmStandardPhysics\_option4}, \texttt{G4EmExtraPhysics}, \texttt{G4HadronElasticPhysicsHP}, \texttt{G4HadronPhysicsQGSP\_BIC\_HP}, \texttt{G4StoppingPhysics}, \texttt{G4IonElasticPhysics} and \texttt{G4Ion\allowbreak QMD\allowbreak Physics}.}
A total of \qty{1.51e5}{} events with a non-zero energy deposit in the phoswich system were recorded.

\section{Results and Analysis}
\label{sec:results}

\subsection{Pulse Shape Discrimination Results}
\label{subsec:PSDResults}
\begin{figure}
    \centering
    \includegraphics[width=0.75\linewidth]{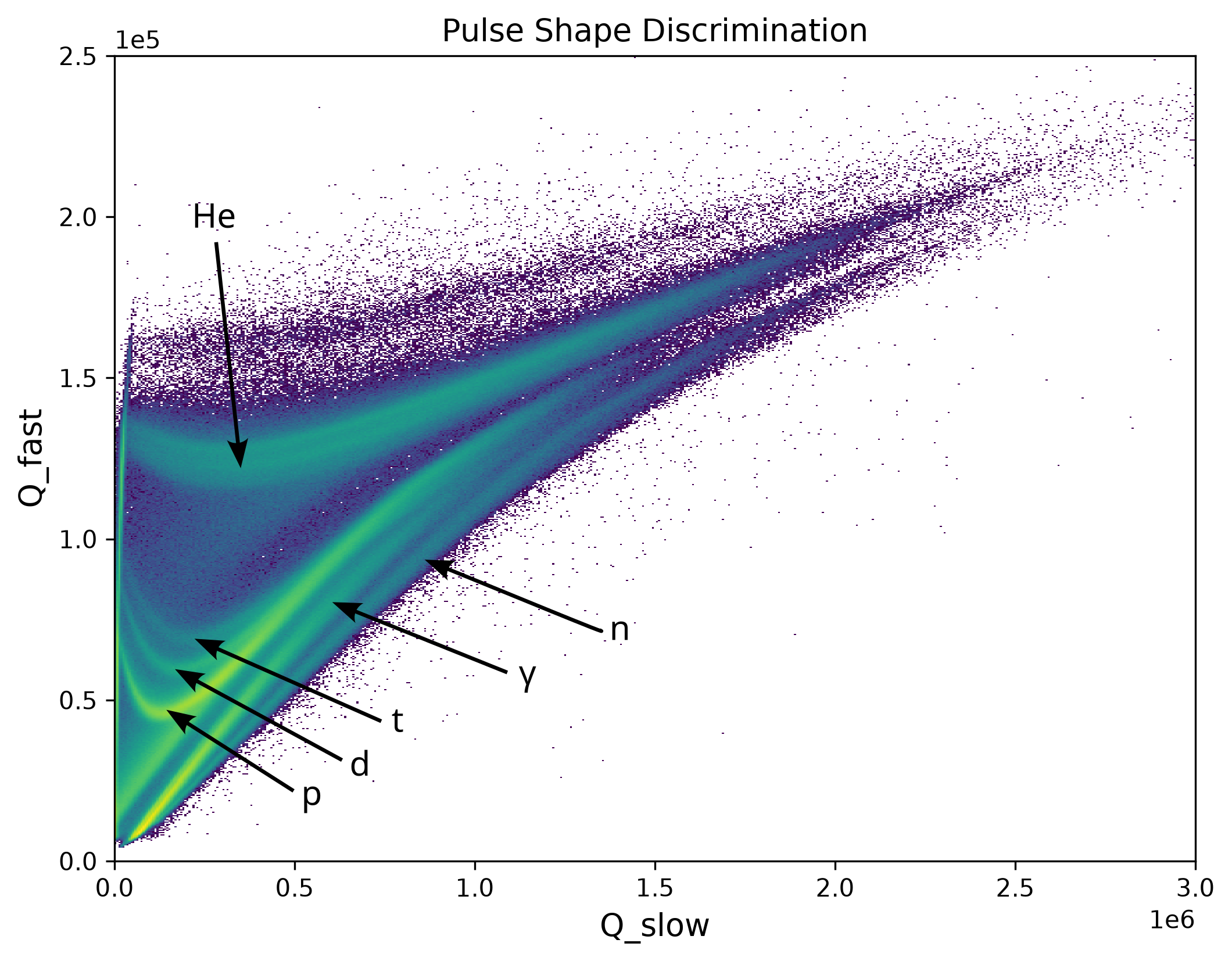}
    \caption{PSD plot of a measurement with a \qty{330.84}{A\mega\electronvolt} Carbon beam impinging on a water phantom. The detector was positioned in the beamline at \qty{1.5}{\meter} distance from the isocenter. The primary beam was fully stopped within the water phantom, so the detector only measured secondary particles resulting from the fragmentation process. Separate structures become visible, which can be assigned to different particle species as marked in the figure.}
    \label{fig:PSD}
\end{figure}

\begin{figure}
    \centering
    \includegraphics[width=0.75\linewidth]{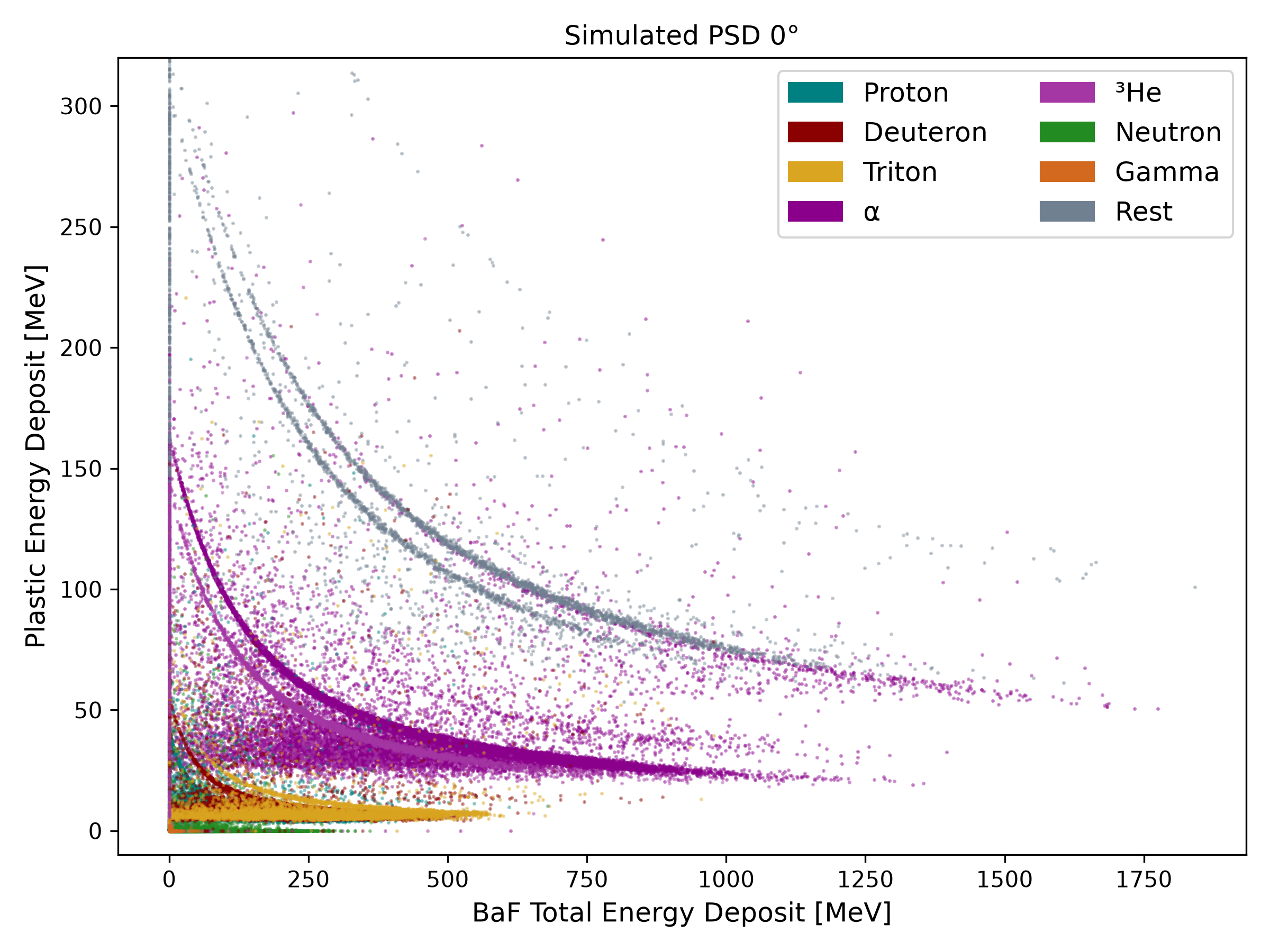}
    \caption{$E_\text{Plastic}$ vs. $E_\text{\ch{BaF_2}}$ plot resulting from the Geant4 simulation of the measurement setup. The energy deposit in the plastic scintillator and \ch{BaF_2} scintillator are scored independently for each particle species.}
    \label{fig:sim_psd}
\end{figure}

Plotting $Q_\text{fast}$ against $Q_\text{slow}$ for each recorded event yields the PSD distribution shown in Figure \ref{fig:PSD}, in which multiple distinct structures are visible.
By plotting the energy deposit in the plastic detector ($E_\text{plastic}$) against the energy deposit in the \ch{BaF_2} ($E_\text{\ch{BaF_2}}$), a similar plot shown in Figure \ref{fig:sim_psd} can be produced with the simulated data, allowing a qualitative particle mapping to the individual structures, which are labeled in Figure \ref{fig:PSD}.
In addition to identifying different elements, this also allows different isotopes of the same element to be distinguished.
The events which lie on a straight line at small $Q_\text{slow}$ values, covering the entire shown range of  $Q_\text{fast}$, result from charged particles which are fully stopped within the plastic detector.
If the scintillation output of the plastic and \ch{BaF_2} could be perfectly separated, these events would lie at $Q_\text{slow}=0$, as seen at $E_\text{\ch{BaF_2}}=0$ in the simulated distribution.
The slight slope in Figure \ref{fig:PSD} indicates a mixing factor in the separation of the plastic and \ch{BaF_2} events.
With an increase of the particles' energies, they reach into the \ch{BaF_2} scintillator, contributing to higher $Q_\text{slow}$ values.
The minima of the curved bands correspond to the energy where the charged particles are minimum ionizing.
With increasing energy, different isotopes of the same element merge into a common band so that they can no longer be separated.
However, there is still a visible separation between the different elements which can be seen for the hydrogen and helium lines.

The lowest band corresponds to protons and other light charged particles produced in reactions of fast neutrons within the \ch{BaF_2} crystal. Since the fast scintillation component of \ch{BaF_2} is suppressed for densely ionizing particles, these events lie below the band corresponding to gammas.
In the simulated results, both lines show up at $E_\text{plastic}\approx0$, since their interaction probability with the \qty{1.5}{\centi\meter} thick plastic scintillator is very small.
As the simulation scores only deposited energies, the separation of these two bands, which originates from the intrinsic pulse shape of \ch{BaF_2}, is not reproduced in Figure \ref{fig:sim_psd}.
The slope of these bands in the measured PSD is mainly caused by the fast scintillation component of the \ch{BaF_2}, which contributes to $Q_\text{fast}$ even when no energy is deposited in the plastic.
Comparing the observed patterns to previously published phoswich PSD measurements by Novotny et al. \cite{Novotny_1998} further confirms the assignment described previously.

\subsection{Relative Particle Yields}
\label{subsec:particleyields}
\begin{figure}
    \centering
    \includegraphics[width=0.75\linewidth]{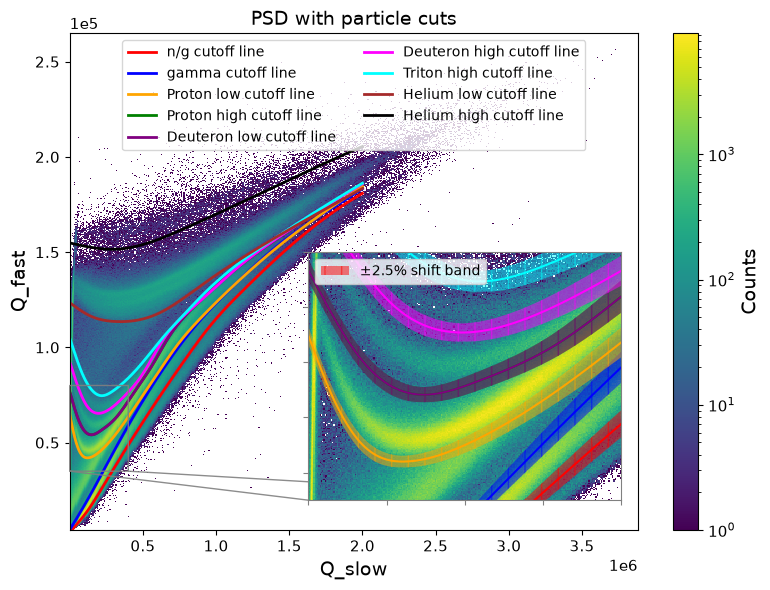}
    \caption{PSD plot of Figure \ref{fig:PSD} with the drawn cut lines used for particle separation. The inset illustrates the range of the 2.5\% deviation used to determine the systematic error for the proton, deuteron, and tritium lines as an example.}
    \label{fig:psd_cuts}
\end{figure}

\begin{figure}
    \centering
    \includegraphics[width=0.75\linewidth]{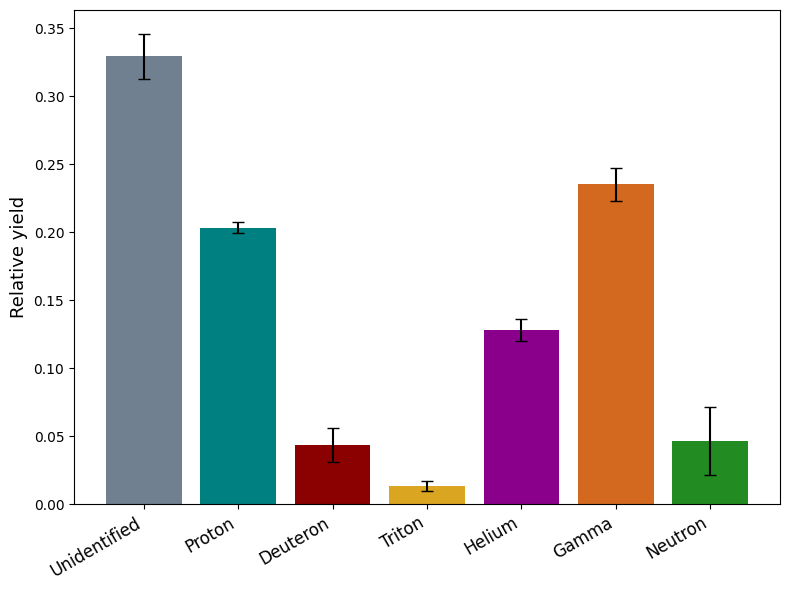}
    \caption{Relative particle yields normalized to 1 extracted from the measurement at MIT using the cuts shown in Figure \ref{fig:psd_cuts}.}
    \label{fig:rel_yield_measurement}
\end{figure}

The clear separation in the PSD plot allows the extraction of energy dependent particle yields by defining cuts around the bands in which an event is identified as a certain particle species.
Figure \ref{fig:psd_cuts} shows the cuts for the PSD from the measurements at MIT.
The uncertainty of the particle yields is given by the statistical error of the event counts and a systematic error estimated by shifting the cut lines by $\pm 2.5\%$ around their $x$ and $y$ values.
The relative particle yields extracted by this method are shown in Figure \ref{fig:rel_yield_measurement}.
The yields are normalized to the total number of analyzed detector events.
The particles labeled as 'Unidentified' are charged particles whose events lie between the set cut lines, i.e. the particles between the lower helium cut line and the higher triton cut line.
Additionally, the events which are fully stopped in the plastic are also not assigned to any particle species unless they are within the cut lines of the bands.
This results in the unidentified particles making up the largest fraction of the relative particle yields.

\begin{figure}
    \centering
    \includegraphics[width=0.75\linewidth]{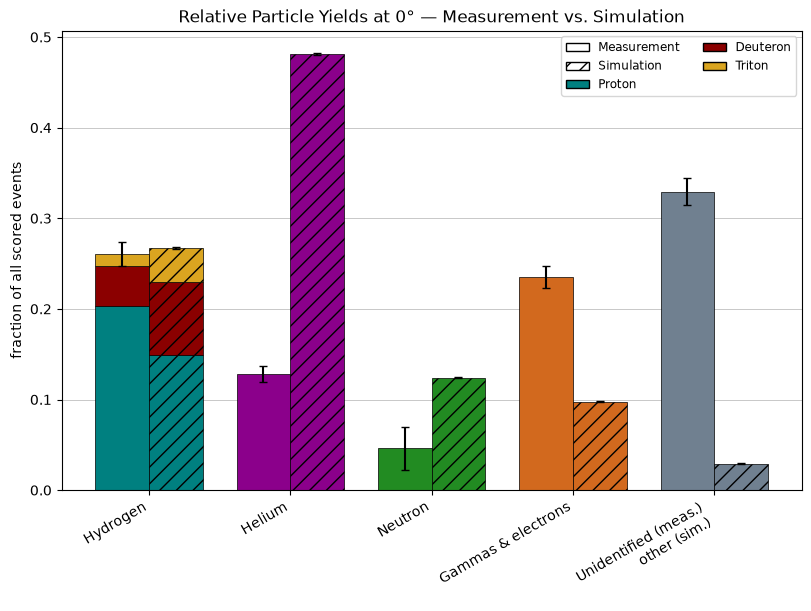}
    \caption{Comparison of particle yields extracted from the measurement with the simulated particle yields.}
    \label{fig:comp}
\end{figure}

Furthermore, the particle yields extracted from the measurement can be compared with the particle yields obtained from the simulation normalized to the total number of detector hits, which are shown in Table \ref{tab:sim_yields_0deg}.
The comparison is shown in Figure \ref{fig:comp}.
It can be seen that the measurement results overestimate the proton contribution while underestimating the deuteron and triton counts.
This indicates a misidentification due to the cut positions, mainly because the region where the hydrogen isotope bands merge is assigned predominantly to protons.

The helium contribution is underestimated in the measurement compared to the simulation.
The most probable cause for this is that only events which lay within the designated area are counted as helium events.
The area between the proton and helium lines as well as the events of particles stopped within the plastic scintillator are not assigned to any particle species in the current selection process.

The measured neutron yield is lower than the simulated one by a factor of two.
In the PSD plot of Figure \ref{fig:PSD} one can see that the neutron line separates from the gamma line only after it reaches a certain $Q_\text{slow}$ value.
Thus, the neutrons can only be separated from gammas if they deposit sufficient energy in the \ch{BaF_2}, leading to a misidentification of neutron events as gammas.
This partly explains the large excess of gamma events in the measurement.
The dominant contribution, however, is the misidentification of electrons as gammas: electrons are not identified at all in the measurement, since they fully mix with the gamma band in the PSD plot, whereas the simulation (Table \ref{tab:sim_yields_0deg}) predicts about ten times as many electrons as gammas.

\begin{table}[htbp]
  \centering
  \caption{Simulated particle yields at 0$^\circ$ ($N = 150\,671$ scored events).}
  \label{tab:sim_yields_0deg}
  \begin{tabular}{lrr}
    \hline
    Particle & Counts & Relative yield [\%] \\
    \hline
    p & 22\,424 & $14.883 \pm 0.092$ \\
    d & 12\,248 & $8.129 \pm 0.070$ \\
    t & 5\,624 & $3.733 \pm 0.049$ \\
    n & 18\,723 & $12.426 \pm 0.085$ \\
    $\gamma$ & 1\,622 & $1.077 \pm 0.027$ \\
    $e^-$ & 13\,086 & $8.685 \pm 0.073$ \\
    $e^{+}$ & 8 & $(5.3 \pm 1.9) \times 10^{-3}$ \\
    \ce{^{3}He} & 3\,743 & $2.484 \pm 0.040$ \\
    \ce{^{4}He} & 68\,522 & $45.48 \pm 0.13$ \\
    \ce{^{6}He} & 300 & $0.199 \pm 0.011$ \\
    \ce{^{8}He} & 3 & $(2.0 \pm 1.1) \times 10^{-3}$ \\
    \ce{Li} & 4\,258 & $2.826 \pm 0.043$ \\
    \ce{Be} & 101 & $0.0670 \pm 0.0067$ \\
    \ce{C} & 3 & $(2.0 \pm 1.1) \times 10^{-3}$ \\
    \ce{N} & 3 & $(2.0 \pm 1.1) \times 10^{-3}$ \\
    \ce{B} & 1 & $(6.6 \pm 6.6) \times 10^{-4}$ \\
    $\pi^-$ & 1 & $(6.6 \pm 6.6) \times 10^{-4}$ \\
    $\pi^+$ & 1 & $(6.6 \pm 6.6) \times 10^{-4}$ \\
    \hline
  \end{tabular}
\end{table}

\section{Conclusion and Outlook}
\label{Sec:Conclusion}

The \ch{BaF_2}-plastic phoswich detector presented here demonstrates the separation of particle species by pulse shape discrimination in the mixed radiation field measured during a beamtime campaign at MIT with \ce{^{12}C}, including the separation of hydrogen and helium isotopes at lower energies.
The band assignment is supported by a Geant4 simulation of the setup and is qualitatively consistent with previously published phoswich PSD data.
These first results confirm that the detector concept is well suited to resolve the mixed radiation fields produced by nuclear fragmentation in ion-beam therapy, although the comparison with the simulated particle yields shows that the particle identification process needs to be improved.

Several steps remain before the detector can be applied for quantitative field characterization.
A full energy calibration of the system is required for each identifiable particle type, which will allow the measured PSD bands to be converted into particle-resolved energy spectra.
Two complementary approaches are planned: the calibration method proposed by Gawlikowicz et al. \cite{Gawlikowicz_Toeke_Schroeder_2002}, which establishes an energy scale for phoswich detectors directly from the measured PSD band structure, and a simulation-guided calibration based on Geant4 predictions of the deposited energy distributions for each particle species.
Combined with future off-axis measurement positions, this calibration will enable relative dosimetry studies at different positions around the treatment target and, eventually, around different target geometries within a treatment room.

\section*{Acknowledgements}
We are indebted to HGS-HIRe and HFHF for their financial support, the Marburg Ion Beam Therapy Center for supporting the beam time and acknowledge René Schubert for support with the detector assembly. 
This project (FKZ: LOEWE/2/16/\-519/\-03/\-09.001(0001)/101) is financed with funds of LOEWE -- Landes-Offensive zur Entwicklung Wissenschaftlich\--öko\-no\-misch\-er Exzellenz, Förderlinie 2: LOEWE -- Schwerpunkte (State Offensive for the Development of Scientific and Economic Excellence).

\bibliography{bib}

@article{Novotny_1998,
  title    = {Performance of the BaF2-calorimeter TAPS},
  volume   = {61},
  rights   = {https://www.elsevier.com/tdm/userlicense/1.0/},
  issn     = {09205632},
  doi      = {10.1016/S0920-5632(97)00552-5},
  number   = {3},
  journal  = {Nuclear Physics B - Proceedings Supplements},
  author   = {Novotny, R.},
  year     = {1998},
  month    = feb,
  pages    = {137–142},
  language = {en}
}

@misc{hamamatsuPhotomultiplierTube,
	author = {},
	title = {{P}hotomultiplier tube {R}2059 | {H}amamatsu {P}hotonics --- hamamatsu.com},
	howpublished = {\url{https://www.hamamatsu.com/eu/en/product/optical-sensors/pmt/pmt_tube-alone/head-on-type/R2059.html}},
	year = {},
	note = {[Accessed 11-03-2026]},
}

@misc{CAENV1730,
  author       = {{CAEN S.p.A.}},
  title        = {{V1730 / V1730S -- 16/8 Channel 14 bit 500 MS/s Digitizer}},
  howpublished = {\url{https://www.caen.it/products/v1730/}},
  note         = {Accessed: 2026-06-25}
}

@article{Gawlikowicz_Toeke_Schroeder_2002,
title={A calibration method for phoswich detectors},
volume={491},
ISSN={01689002},
DOI={10.1016/S0168-9002(02)01230-5},
number={1–2},
journal={Nuclear Instruments and Methods in Physics Research Section A: Accelerators, Spectrometers, Detectors and Associated Equipment},
author={Gawlikowicz, W. and Tõke, J. and Schröder, W.U.},
year={2002},
month=sep,
pages={181–193},
language={en}
}

@misc{eljentechnologyEJ200EJ204,
	author = {Super User},
	title = {{E}{J}-200, {E}{J}-204, {E}{J}-208, {E}{J}-212 - {P}lastic {S}cintillators - {E}ljen {T}echnology --- eljentechnology.com},
	howpublished = {\url{https://eljentechnology.com/products/plastic-scintillators/ej-200-ej-204-ej-208-ej-212}},
	year = {},
	note = {[Accessed 08-07-2026]},
}

@article{bolzonella_outfield_2025,
	title = {Out‐of‐field neutron radiation from clinical proton, helium, carbon, and oxygen ion beams},
	issn = {0094-2405, 2473-4209},
	url = {https://aapm.onlinelibrary.wiley.com/doi/10.1002/mp.17797},
	doi = {10.1002/mp.17797},
	language = {en},
	urldate = {2025-04-09},
	journal = {Medical Physics},
	author = {Bolzonella, Matteo and Caresana, Marco and Cirillo, Andrea and others},
	month = apr,
	year = {2025},
	pages = {mp.17797},
}

@article{gesson_calibration_2026,
	title = {Calibration of a {$\Delta${\textit{E}}-{\textit{E}}} telescope based on {CeBr}$_{\textrm{3}}$ scintillator for secondary charged particles measurements in hadron therapy},
	volume = {21},
	issn = {1748-0221},
	url = {https://iopscience.iop.org/article/10.1088/1748-0221/21/01/P01037},
	doi = {10.1088/1748-0221/21/01/P01037},
	language = {en},
	number = {01},
	urldate = {2026-06-10},
	journal = {Journal of Instrumentation},
	author = {Gesson, L. and Gross, J. and Mozzi, C. and others},
	month = jan,
	year = {2026},
	pages = {P01037},
}

@article{TAKADA2001512,
title = {Neutron spectrometry in a mixed field of neutrons and protons with a phoswich neutron detector: Part II: application of the phoswich neutron detector to neutron spectrum measurements},
journal = {Nuclear Instruments and Methods in Physics Research Section A: Accelerators, Spectrometers, Detectors and Associated Equipment},
volume = {465},
number = {2},
pages = {512-524},
year = {2001},
issn = {0168-9002},
doi = {https://doi.org/10.1016/S0168-9002(01)00614-3},
url = {https://www.sciencedirect.com/science/article/pii/S0168900201006143},
author = {M. Takada and S. Taniguchi and T. Nakamura and K. Fujitaka},
}

@article{tran_review_2025,
	title = {Review of solid-state detectors for out-of-field dosimetry and microdosimetry in particle therapy},
	volume = {182},
	issn = {13504487},
	url = {https://linkinghub.elsevier.com/retrieve/pii/S1350448725000150},
	doi = {10.1016/j.radmeas.2025.107386},
	language = {en},
	urldate = {2026-07-10},
	journal = {Radiation Measurements},
	author = {Tran, Linh and Oancea, Cristina and Kodaira, Satoshi and others},
	month = mar,
	year = {2025},
	pages = {107386},
}

@article{marafini_mondo_2016,
	title = {{MONDO}: {A} neutron tracker for particle therapy secondary emission fluxes measurements},
	volume = {824},
	issn = {01689002},
	shorttitle = {{MONDO}},
	url = {https://linkinghub.elsevier.com/retrieve/pii/S0168900215013480},
	doi = {10.1016/j.nima.2015.10.109},
	language = {en},
	urldate = {2026-07-10},
	journal = {Nuclear Instruments and Methods in Physics Research Section A: Accelerators, Spectrometers, Detectors and Associated Equipment},
	author = {Marafini, M. and Patera, V. and Pinci, D. and others},
	month = jul,
	year = {2016},
	pages = {210--211},
}

@article{marafini_secondary_2017,
	title = {Secondary radiation measurements for particle therapy applications: nuclear fragmentation produced by$^{\textrm{4}}$ {He} ion beams in a {PMMA} target},
	volume = {62},
	issn = {0031-9155, 1361-6560},
	shorttitle = {Secondary radiation measurements for particle therapy applications},
	url = {https://iopscience.iop.org/article/10.1088/1361-6560/aa5307},
	doi = {10.1088/1361-6560/aa5307},
	language = {en},
	number = {4},
	urldate = {2026-07-10},
	journal = {Physics in Medicine \& Biology},
	author = {Marafini, M and Paramatti, R and Pinci, D and others},
	month = feb,
	year = {2017},
	pages = {1291--1309},
}

@article{toppi_monitoring_2021,
	title = {Monitoring {Carbon} {Ion} {Beams} {Transverse} {Position} {Detecting} {Charged} {Secondary} {Fragments}: {Results} {From} {Patient} {Treatment} {Performed} at {CNAO}},
	volume = {11},
	issn = {2234-943X},
	shorttitle = {Monitoring {Carbon} {Ion} {Beams} {Transverse} {Position} {Detecting} {Charged} {Secondary} {Fragments}},
	url = {https://www.frontiersin.org/articles/10.3389/fonc.2021.601784/full},
	doi = {10.3389/fonc.2021.601784},
	language = {en},
	urldate = {2026-07-10},
	journal = {Frontiers in Oncology},
	author = {Toppi, Marco and Baroni, Guido and Battistoni, Giuseppe and others},
	month = jun,
	year = {2021},
	pages = {601784},
}

@article{rucinski_secondary_2018,
	title = {Secondary radiation measurements for particle therapy applications: charged particles produced by$^{\textrm{4}}$ {He} and$^{\textrm{12}}$ {C} ion beams in a {PMMA} target at large angle},
	volume = {63},
	issn = {0031-9155, 1361-6560},
	shorttitle = {Secondary radiation measurements for particle therapy applications},
	url = {https://iopscience.iop.org/article/10.1088/1361-6560/aaa36a},
	doi = {10.1088/1361-6560/aaa36a},
	language = {en},
	number = {5},
	urldate = {2026-07-13},
	journal = {Physics in Medicine \& Biology},
	author = {Rucinski, A and Battistoni, G and Collamati, F and others},
	month = mar,
	year = {2018},
	pages = {055018},
}

@article{muraro_monitoring_2016,
	title = {Monitoring of {Hadrontherapy} {Treatments} by {Means} of {Charged} {Particle} {Detection}},
	volume = {6},
	issn = {2234-943X},
	url = {http://journal.frontiersin.org/Article/10.3389/fonc.2016.00177/abstract},
	doi = {10.3389/fonc.2016.00177},
	language = {en},
	urldate = {2026-07-13},
	journal = {Frontiers in Oncology},
	author = {Muraro, Silvia and Battistoni, Giuseppe and Collamati, Francesco and others},
	month = aug,
	year = {2016},
}

@article{uher_detection_2011,
	title = {Detection of fast neutrons with particle tracking detector {Timepix} combined with plastic scintillator},
	volume = {46},
	issn = {1350-4487},
	url = {https://www.sciencedirect.com/science/article/pii/S1350448711002216},
	doi = {https://doi.org/10.1016/j.radmeas.2011.05.054},
	number = {12},
	journal = {Radiation Measurements},
	author = {Uher, J. and Jakubek, J.},
	year = {2011},
	pages = {1624--1627},
}

@article{akselrod_fluorescent_2018,
	title = {Fluorescent nuclear track detectors – {Review} of past, present and future of the technology},
	volume = {117},
	issn = {1350-4487},
	url = {https://www.sciencedirect.com/science/article/pii/S1350448717307862},
	doi = {https://doi.org/10.1016/j.radmeas.2018.07.005},
	journal = {Radiation Measurements},
	author = {Akselrod, Mark and Kouwenberg, Jasper},
	year = {2018},
	pages = {35--51},
}

@misc{Geant4, title={Download Geant4-11.4.2}, url={https://geant4.web.cern.ch/download/11.4.2.html}, journal={Geant4}, author={Cosmo, Gabriele}}

@article{Richardson_2026, title={45. Monte Carlo Particle Numbering Scheme}, author={Richardson, P}, year={2026}, language={en} }

@article{AGOSTINELLI2003250,
title = {Geant4—a simulation toolkit},
journal = {Nuclear Instruments and Methods in Physics Research Section A: Accelerators, Spectrometers, Detectors and Associated Equipment},
volume = {506},
number = {3},
pages = {250-303},
year = {2003},
issn = {0168-9002},
doi = {https://doi.org/10.1016/S0168-9002(03)01368-8},
url = {https://www.sciencedirect.com/science/article/pii/S0168900203013688},
author = {S. Agostinelli and J. Allison and K. Amako and others},
}

@ARTICLE{Allison_Geant,
  author={Allison, J. and Amako, K. and Apostolakis, J. and others},
  journal={IEEE Transactions on Nuclear Science}, 
  title={Geant4 developments and applications}, 
  year={2006},
  volume={53},
  number={1},
  pages={270-278},
  doi={10.1109/TNS.2006.869826}}

@article{ALLISON2016186,
title = {Recent developments in Geant4},
journal = {Nuclear Instruments and Methods in Physics Research Section A: Accelerators, Spectrometers, Detectors and Associated Equipment},
volume = {835},
pages = {186-225},
year = {2016},
issn = {0168-9002},
doi = {https://doi.org/10.1016/j.nima.2016.06.125},
url = {https://www.sciencedirect.com/science/article/pii/S0168900216306957},
author = {J. Allison and K. Amako and J. Apostolakis and others},
}

@inproceedings{Scheeler:IPAC2016-TUPOY004,
  author    = {Scheeler, U. and Krantz, C. and Sievers, S. and others},
  title     = {Recommissioning of the {Marburg} Ion-Beam Therapy Centre ({MIT}) Accelerator Facility},
  booktitle = {Proceedings of the 7th International Particle Accelerator Conference (IPAC 2016)},
  year      = {2016},
  paper     = {TUPOY004},
  url       = {https://proceedings.jacow.org/ipac2016/papers/tupoy004.pdf},
}

@article{witt2025proton,
  title={Proton and carbon ion beam spot size measurement using 5 different detector types},
  author={Witt, M Sc Matthias and Weber, Uli and Adeberg, Sebastian and Baumann, Kilian-Simon and Zink, Klemens},
  journal={International Journal of Particle Therapy},
  volume={15},
  pages={100638},
  year={2025},
  publisher={Elsevier}
}

@article{zink2024organization,
  title={Organization and operation of multi particle therapy facilities: the Marburg Ion-Beam Therapy Center, Germany (MIT)},
  author={Zink, Klemens and Baumann, Kilian Simon and Theiss, Ulrike and others},
  journal={Health and Technology},
  volume={14},
  number={5},
  pages={929--938},
  year={2024},
  publisher={Springer}
}

@article{witt2026feasibility,
  title={Feasibility of proton daily QA prototype for pencil beam scanning carbon ion beam therapy},
  author={Witt, Matthias and Flatten, Veronika and Sch{\"o}nfeld, Andreas and others},
  journal={Journal of Applied Clinical Medical Physics},
  volume={27},
  number={2},
  pages={e70502},
  year={2026},
  publisher={Wiley Online Library}
}

@article{WilkinsonPhoswich,
    author = {Wilkinson, D. H.},
    title = {The Phoswich—A Multiple Phosphor},
    journal = {Review of Scientific Instruments},
    volume = {23},
    number = {8},
    pages = {414-417},
    year = {1952},
    month = {08},
    issn = {0034-6748},
    doi = {10.1063/1.1746324},
    url = {https://doi.org/10.1063/1.1746324},
    eprint = {https://pubs.aip.org/aip/rsi/article-pdf/23/8/414/19065326/414_1_online.pdf},
}

@article{GolovkovFragmentation,
author = {Golovkov, M. and Aleksandrov, D and Chulkov, L. and Kraus, G and Schardt, Dieter},
year = {1997},
month = {01},
pages = {},
title = {Fragmentation of 270 A MeV carbon ions in water},
journal = {Advances in Hadrontherapy}
}

@ARTICLE{ChandrikamohanPSD,
  author={Chandrikamohan, Pramoth and DeVol, Timothy A.},
  journal={IEEE Transactions on Nuclear Science}, 
  title={Comparison of Pulse Shape Discrimination Methods for Phoswich and CsI:Tl Detectors}, 
  year={2007},
  volume={54},
  number={2},
  pages={398-403},
  doi={10.1109/TNS.2007.892943}}

@Article{MinPhoswich,
AUTHOR = {Min, Sujung and Seo, Bumkyung and Roh, Changhyun and Hong, Sangbum and Cheong, JaeHak},
TITLE = {Phoswich Detectors in Sensing Applications},
JOURNAL = {Sensors},
VOLUME = {21},
YEAR = {2021},
NUMBER = {12},
ARTICLE-NUMBER = {4047},
URL = {https://www.mdpi.com/1424-8220/21/12/4047},
PubMedID = {34208411},
ISSN = {1424-8220},
DOI = {10.3390/s21124047}
}

@ARTICLE{Pots2020-um,
  title     = "Exploiting cross-luminescence in {BaF2} for ultrafast timing
               applications using deep-ultraviolet sensitive {HPK} silicon
               photomultipliers",
  author    = "Pots, Rosalinde Hendrika and Auffray, Etiennette and Gundacker,
               Stefan",
  journal   = "Front. Phys.",
  publisher = "Frontiers Media SA",
  volume    =  8,
  month     =  oct,
  year      =  2020,
  copyright = "https://creativecommons.org/licenses/by/4.0/"
}

@ARTICLE{Van_Eijk1994-sy,
  title     = "Cross-luminescence",
  author    = "van Eijk, C W E",
  journal   = "J. Lumin.",
  publisher = "Elsevier BV",
  volume    = "60-61",
  pages     = "936--941",
  month     =  apr,
  year      =  1994,
  language  = "en"
}

\end{document}